\documentclass[9pt,twocolumn,twoside]{opticajnl}
\journal{opticajournal}

\setboolean{shortarticle}{true}

\usepackage{lineno}

\usepackage{xcolor}
\usepackage{amsmath,amssymb}
\newcommand{\vect}[1]{\boldsymbol{#1}}
\newcommand{\dd}{\mathrm{d}}
\newcommand{\TT}{\vect{T}}
\newcommand{\truffle}{TRUFFLE}
\newcommand{\runin}[1]{\par\noindent\textbf{#1.}\ }

\title{Tip/tilt from Laser Guide Stars by Curvature Integration Based on a Multi-Layer Frozen-Flow Decomposition}

\author[1,*]{Ronald Holzl\"ohner}
\author[1]{Johann Kolb}
\affil[1]{European Southern Observatory, Karl-Schwarzschild-Str.~2, 85748 Garching bei M\"unchen, Germany}
\affil[*]{rholzloe@eso.org}

\begin{abstract}
Laser guide stars (LGS) cannot measure the atmospheric tip/tilt (TT)\@. \truffle\ (Tip/tilt Reconstruction from Upwind Frozen-Flow Leading Edges) recovers it from TT-free LGS wavefront-sensor data: after a frozen-flow decomposition into translating layers, the Leibniz--Reynolds transport theorem gives each layer's TT rate as the integral of its slopes along the pupil boundary. In simulation, its coherence with the true TT is 0.994 (2--10\,Hz). On~89\,s of four-LGS telemetry of the ESO Adaptive Optics Facility, without any parameter fitted to the natural guide star, it correlates with the star's TT at 0.76 (0.5--10\,Hz), limited mainly by non-frozen ground turbulence.
\end{abstract}

\setboolean{displaycopyright}{false}

\begin{document}

\maketitle

\runin{Introduction}
Laser guide stars (LGS) give adaptive optics (AO) systems a bright wavefront reference anywhere on sky, but they leave the tip/tilt (TT) undetermined: the laser beam is deflected by the turbulence on its way up to the sodium layer, and the plume wanders across it. The LGS image motion is the sum of this uplink wander, vibrations of the launch telescope and the downlink TT; on the ESO Adaptive Optics Facility (AOF) it is two to six times larger than the TT of a natural guide star (NGS), and only its slowest part, below about 0.5\,Hz, is partly canceled between up- and downlink~\cite{Rigaut1992}.
Therefore, a bright enough NGS up to 30\,arcsec (in some modes 60\,arcsec) from the science object is required to measure TT, which limits the sky coverage~\cite{Davies2012}.

Several remedies have been proposed: auxiliary telescopes viewing the LGS from the side~\cite{Ragazzoni1995},
the polychromatic LGS, which derives tip/tilt from the chromatic dispersion between two wavelengths~\cite{Foy1995}, the propagation-delay (time-delay) method, which exploits the light travel time between the turbulent layers and the sodium layer to retrieve the high-frequency tip/tilt~\cite{Ragazzoni1996, Boettger2026},
aperture-size diversity at the laser launch telescope, which estimates the uplink tip/tilt from concentric receiver apertures of different diameters~\cite{Jouve2026}, both of which require a monostatic launch,
trilateration of the sodium plume~\cite{Barrett2026}, and the pre-compensation of the laser uplink, demonstrated in the
LATTE experiment~\cite{Hartley2026LATTE}.
All of these approaches require additional hardware -- extra lasers, launch or receiving telescopes, or detectors -- which motivates methods that use only the LGS wavefront-sensor (WFS) data and the telescope telemetry, such as the tomographic estimation of the uplink tip/tilt of each LGS from the subapertures of the other LGS WFSs that view its upgoing beam~\cite{Reeves2016}. \truffle\ (Tip/tilt Reconstruction from Upwind Frozen-Flow Leading Edges) uses time instead of geometry: it~discards the LGS tip/tilt altogether and works with any launch geometry, in principle with a single LGS.

Taylor's frozen-flow hypothesis~\cite{Taylor1938} assumes that turbulence is carried across the pupil by the wind without changing on the time scale of the crossing. AO telemetry has confirmed frozen flow for one to three dominant layers most of the time~\cite{Schoeck2000,Poyneer2009}, and multi-layer decompositions of WFS time series now estimate the wind velocity and strength of each layer~\cite{Berdeu2025}.
Frozen flow is not the whole picture: some layers ``boil'', i.e., evolve while they move, and dome seeing and slowly moving, evolving turbulence near the ground are not frozen at all.

A frozen-flow decomposition is valuable in its own right: it yields the $C_n^2$ and wind profiles, allows scintillation to be quantified and enables predictive AO control~\cite{Poyneer2007}. Here we show that it also provides the LGS tip/tilt, in simulation and on sky.

\begin{figure}[tbp]
\centering
\includegraphics[width=0.85\linewidth]{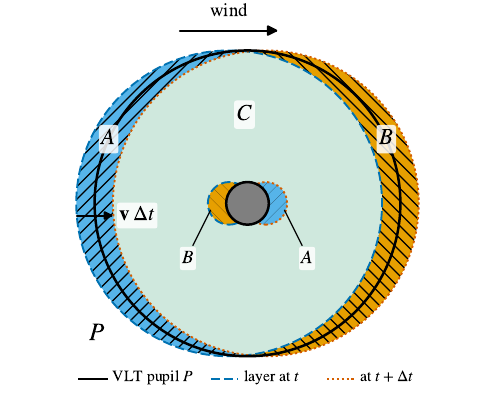}
\caption{VLT pupil~$P$ (8\,m, central obscuration 1.1\,m, drawn to scale; solid) and the footprint of a frozen layer at time~$t$ (blue, dashed) and $t+\Delta t$ (orange, dotted), advancing by~$\vect v\,\Delta t$: turbulent~air enters in $A$ (shift enlarged), leaves in $B$ and is seen in both frames in~$C$.}
\label{fig:crescents}
\end{figure}

\runin{Principle of the method}
Consider one frozen layer (Fig.~\ref{fig:crescents}). Between two WFS frames, the pupil~$P$ moves over the layer by $\vect v\,\Delta t$: fresh turbulence enters through the upwind crescent~$A$, turbulence leaves through the downwind crescent~$B$, and the lentil-shaped region~$C$ is seen in both frames. At the central obscuration the roles of the inner crescents are reversed. The tip/tilt, i.e., the pupil-averaged slope, therefore changes only by what enters and leaves,
\begin{equation}
  \Delta\TT = \frac{1}{|P|}\Big(\int_{A}\vect g\,\dd A - \int_{B}\vect g\,\dd A\Big),
\label{eq:discrete}
\end{equation}
where $\vect g$ is the slope field of the layer and $|P|$ the pupil area. The crescents are only $v\,\Delta t$ wide, 1--5\,cm per millisecond frame against 0.2\,m subapertures, so Eq.~(\ref{eq:discrete}) cannot be evaluated on the measured slopes directly; it needs the layer's slope field between the subaperture centers, which the frozen-flow decomposition provides.

Let the layer phase be $\varphi(\vect r,t)=\varphi_0(\vect r-\vect v t)$ and its slope $\vect g=\nabla\varphi$. The tip/tilt equals $\TT(t)=|P|^{-1}\int_P\vect g\,\dd A$. Frozen flow implies $\partial_t\vect g=-(\vect v\cdot\nabla)\vect g$, hence
\begin{equation}
  \frac{\dd\TT}{\dd t}
  = -\frac{1}{|P|}\int_P \mathsf H\,\vect v\;\dd A
  = -\frac{1}{|P|}\oint_{\partial P}\vect g\,(\vect v\cdot\vect n)\;\dd l ,
  \label{eq:boundary}
\end{equation}
where ${\mathsf H} = \partial_{x,y}\vect g$ is the Hessian ($2\times2$ curvature matrix) of $\varphi$, $\partial P$ comprises the outer rim and the rim of the obscuration, and $\vect n$ is the outward normal of~$P$. Equivalently, in the co-moving frame of the phase screen, the pupil is a domain moving with velocity $-\vect v$, and Eq.~(\ref{eq:boundary}) is the Leibniz--Reynolds transport theorem for the integral of $\vect g$ over a moving domain~\cite{Flanders1973}. Equation~(\ref{eq:discrete}) is its discrete form.

The mean slope measured by the LGS WFS differs significantly from the NGS tip/tilt due to the uplink tip/tilt, vibrations and jitter-loop corrections, so in practice, each frame's mean slope is removed in the processing. Since $\oint_{\partial P}(\vect v\cdot\vect n)\,\dd l=\int_P\nabla\cdot\vect v\,\dd A=0$ for a uniform velocity, the offset drops out of Eq.~(\ref{eq:boundary}): $\dd\TT/\dd t$ is observable from tip/tilt-free data, and $\TT$ itself is determined up to a constant. The lowest frequencies, where the integration accumulates errors, must still come from a (faint, slow) NGS.\ It remains to be studied how far away from the science object this NGS may be located maximally, relative to the isokinetic angle.

The measured slopes are the sum over layers $\ell$, each with its own velocity $\vect v_\ell$, so Eq.~(\ref{eq:boundary}) must be applied per layer, with each layer's own curvature $\mathsf H_\ell$ and velocity, and integrated in time:
\begin{equation}
  \TT(t) = \TT(t_0) - \sum_\ell \int_{t_0}^{t} \langle \mathsf H_\ell \rangle_P \, \vect v_\ell \;\dd t' ,
\label{eq:truffle}
\end{equation}
where $\langle\cdot\rangle_P$ is the mean over the pupil; this is the \truffle\ estimate. It requires a decomposition of the WFS time series into frozen-flow layer maps, here obtained by a joint maximum-a-posteriori (MAP) fit of translating von~K\'arm\'an layers (strengths by expectation-maximization, preconditioned conjugate gradients) to all frames of a data window~\cite{TOFFEE}, i.e., non-causally, on archived data.
For an LGS, the layer maps are compressed by the cone effect, requiring a rescaling once the layer altitudes are known, which a single LGS must take from an external $C_n^2$ profiler. In practice, we evaluate Eq.~(\ref{eq:truffle}) exactly by sampling each interpolated layer map at the pupil position of every frame and averaging it over the pupil, so no time integration is needed.
The same maps give the other low-order modes of the atmospheric wavefront; focus is the useful case, because an LGS confuses it with the motion of the sodium layer.

The same principle appears in aero-optics, where the ``stitching method'' of Kemnetz and Gordeyev~\cite{Kemnetz2022} recovers the unsteady tilt of wavefronts in convective flows. That method treats a single convecting flow and is applied along the flow direction only, while \truffle\ handles several layers moving in arbitrary directions, separated by the frozen-flow decomposition, in the LGS geometry, and derives tip/tilt along and across the wind.

\begin{figure}[tbp]
\centering
\includegraphics[width=\linewidth]{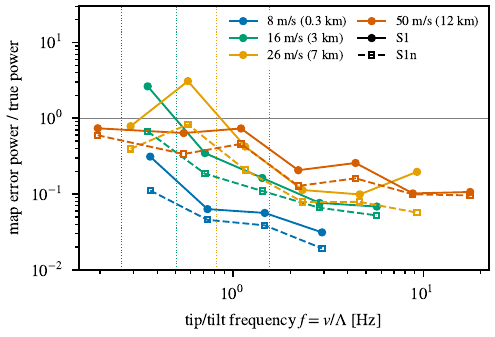}
\caption{Error power of the fitted layer maps relative to their true power per octave of the scale $\Lambda$ along the track, at the tip/tilt frequency $f=v/\Lambda$ (S1 solid, S1n dashed); dotted: $v/(4D)$ of each layer.}
\label{fig:scales}
\end{figure}

\runin{Weakly constrained scales}
Because each frame's tip/tilt is removed, a layer's large scales are pieced together from crescent increments while the pupil crosses them, a random walk whose error grows with the number of steps. Scales larger than about one to two pupil diameters are never seen whole, and can be exchanged between layers with similar winds. A scale $\Lambda$ of a layer moving at speed~$v$ appears in the tip/tilt at the frequency $f=v/\Lambda$, so, with $D$ the pupil diameter, \truffle\ is accurate for $f\gtrsim v/(2\text{--}4\,D)$ (Fig.~\ref{fig:scales}); below, a slow NGS must take over (not used here).

\begin{figure}[tbp]
\centering
\includegraphics[width=\linewidth]{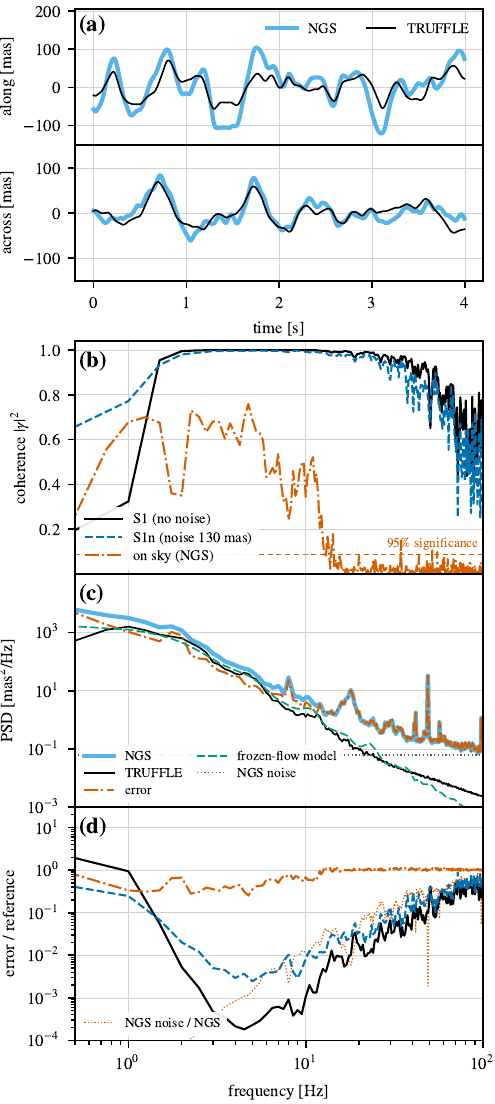}
\caption{AOF on-sky data, with the simulations S1 (no noise) and S1n (130\,mas noise) in (b) and (d). (a)~Tip/tilt along and across the wind, NGS (blue) and \truffle\ (black, mean of four LGS), 0.5--10\,Hz; a~4\,s stretch at the 90th percentile of the correlation (mean of the two axes: 0.84; median~0.76).
(b)~Coherence with the reference, tip and tilt pooled: S1,~S1n against the true tip/tilt; on sky against the NGS (89\,s), with its 95\% significance level.
(c)~On-sky spectra; model: frozen-flow G-tilt of the fitted layers.
(d)~Error spectrum relative to the reference spectrum; dotted: NGS~noise relative to the NGS.}
\label{fig:sim}
\end{figure}

\runin{Simulation}
In simulation S1, we generate four frozen von~K\'arm\'an layers ($L_0=25$\,m) at line-of-sight distances of 0.3, 3, 7 and 12\,km with speeds of 8.3, 16.1, 26.2 and 49.8\,m/s in four different directions, seen by one sodium LGS at $20^\circ$ zenith angle through an 8\,m pupil with a 1.1\,m central obscuration and a $40\times40$ Shack--Hartmann WFS at 1\,kHz for~10\,s. The screens are translated exactly by Fourier phase shifts.
Each frame's mean slope is removed before the fit, as for real LGS data, and we add white WFS noise of 130\,mas rms per slope (S1n), as measured on sky below, or none~(S1). The frozen-flow decomposition finds the layers blindly, by a space--time correlation search over velocity, followed by a joint MAP fit of the layer maps to all frames;
it recovers all four velocities to within~0.05\,m/s. In~2--10\,Hz the coherence between \truffle\ and the true tip/tilt is 0.994 (S1n) and 0.999 (S1), and the error carries 1.1\% and 0.2\% of the tip/tilt power (Fig.~\ref{fig:sim}).
The error spectrum rises steeply below about 1.5\,Hz, where the integration of Eq.~(\ref{eq:boundary}) accumulates the errors of the weakly constrained large scales, close to $v/(4D)\approx1.6$\,Hz for the fastest layer.

\runin{Why test on sky now}
A simulation of the real atmosphere is only as good as its model of the turbulence that is not frozen, and that turbulence -- dome seeing and slow, evolving layers near the ground -- is neither well measured nor well modeled.
The decisive test is a blind one: \truffle\ estimated from LGS data alone and compared with the tip/tilt of a real NGS that the method never sees.

\runin{On-sky data and preliminary results}
The AOF on the VLT Unit Telescope~4~\cite{Oberti2018} has four sodium LGS 10.25\,arcsec off axis (GALACSI Narrow-Field Mode), each observed by a $40\times40$ Shack--Hartmann WFS at 1\,kHz (1240 illuminated subapertures, 0.2\,m each), and an infrared $2\times2$ Shack--Hartmann tip/tilt sensor (IRLOS; InfraRed Low Order Sensor) on an NGS, read at~500\,Hz.
We use three technical data sets of 30\,s recorded on 22~June 2026 between 07:27 and 07:30\,UT (zenith angle $11.6^\circ$, seeing 0.6--0.7\,arcsec at 500\,nm), 89\,s in total, with the pseudo-open-loop (POL) LGS slopes reconstructed from the loop telemetry and the NGS tip/tilt from the IRLOS gradients, recorded with the tip/tilt loop open.
The four LGS are decomposed jointly into frozen-flow layers~\cite{TOFFEE} in 5\,s windows (common layer velocities, but one map per layer and LGS, because the four footprints differ) using a non-causal algorithm with the layer distances from the relative shifts of the four LGS footprints (for the cone correction). We include slowly evolving layers and a quasi-static screen in the pupil in the model, and use an explicit spectral filter in the final solve: we solve $(\mathbf{A}+\mu\,\mathbf{P}^{-1})\,\mathbf{x}=\mathbf{b}$, with $\mathbf{A}$ the MAP normal matrix and $\mathbf{P}$ its Fourier preconditioner, which damps each eigenmode of $\mathbf{P}\mathbf{A}$, with eigenvalue $\theta$, by $\theta/(\theta+\mu)$ and so suppresses the weakly determined large-scale modes; $\mu=0.1$ is chosen from the LGS data alone, by cross-validation on held-out blocks of 100--200\,ms.
The WFS noise is about 130\,mas rms per slope (more at the partly lit pupil edge; the fit weights each subaperture by its measured noise). Each window contains four to five frozen layers between 2.3 and 10.6\,km above the telescope (vertical heights; the telescope is at 2.6\,km a.s.l.), moving at 24 to 52\,m/s, plus slow, evolving turbulence within a few hundred meters of the telescope ($<5$\,m/s). Their summed turbulence strength, $\int C_n^2\,\dd h =3.0\times10^{-13}\,\mathrm{m}^{1/3}$ (median over the windows; $r_0 = 0.17$\,m at 500\,nm), agrees with the on-board $C_n^2$ profiler~\cite{GarciaRissmann2015}
 for the same minutes ($2.9$--$3.5\times10^{-13}\,\mathrm{m}^{1/3}$, $r_0 = 0.15$--$0.17$\,m), which also puts the largest share near the ground; the profiler places the free-atmosphere layers about one of its altitude bins higher (4.4--4.9 and 11.7\,km instead of about 3.1 and 10.5\,km).

\truffle\ uses the frozen layers only: the tip/tilt computed from the evolving layers is incoherent with the NGS (correlation~0.04). \truffle\ is computed from the layer maps of each LGS and averaged over the four LGS, and the mean is compared with the NGS without any fitted parameter -- no gain, no delay, no rotation. Just one correction of the reference is needed: IRLOS sees the NGS after the deformable secondary mirror (DSM)\@. The high-order loop, closed on the LGS, keeps Zernike tip/tilt (Z-tilt, the best-fit plane) out of the DSM commands, but it corrects the coma-like modes, and these carry G-tilt, the pupil-mean slope that \truffle\ estimates. IRLOS therefore misses the part of the atmospheric G-tilt that the DSM has already corrected. This part follows exactly from the DSM commands and the LGS interaction matrix (17--22\,mas rms); we add it to the IRLOS tip/tilt, so that the reference equals the full atmospheric G-tilt.

\runin{Results on sky}
Over the 89\,s, \truffle\ correlates with the NGS tip/tilt at 0.76 in 0.5--10\,Hz
(single LGS 0.74--0.76; 0.67, 0.74 and 0.84 in the three data sets; 0.57--0.91 in single 5\,s stretches, Fig.~\ref{fig:sim}(a)); subtracted with unit gain, it leaves 46\% of the open-loop tip/tilt power in this band (rms ratio 0.675).
 The coherence [Fig.~\ref{fig:sim}(b)] averages 0.55 in 0.5--2\,Hz and 0.53 in 2--10\,Hz (up to 0.76), and stays well above its 95\%~significance level (0.09) up to~12\,Hz; band by band, the correlation is 0.77 (0.5--2\,Hz) and 0.79 (2--10\,Hz).
Correlation and coherence do not depend on the slope scales of the two sensors, whose optical gains are uncertain on sky (about 0.9 instead of 0.83\,arcsec per pixel for the LGS WFS, and anywhere between 0.078 and 0.2 for IRLOS, depending on the conditions); transfer gains and error ratios do.

Three effects limit the agreement, each in its own band.
(i)~\emph{Low frequencies, $f\lesssim v/(4D)$.} For the frozen layers of this night, $v=31$\,m/s ($C_n^2$-weighted) and $v/(4D)\approx1$\,Hz. This is the band where an NGS, even a faint and slow one, measures the tip/tilt accurately~(Fig.~\ref{fig:scales}). The two estimates are naturally combined by sensor fusion: the~low-pass of the NGS tip/tilt plus the complementary high-pass of \truffle, with zero-phase filters in post-processing and causal ones, or a Kalman estimator, in real time. Niero et~al.~\cite{Niero1998}\ proposed this frequency splitting, with causal Butterworth filters in the tip/tilt loop and a crossover of 1--2.5\,Hz, for the high-frequency tilt of the propagation-delay method. On our data, with a crossover at 0.5\,Hz, adding \truffle\ to the low-passed NGS lowers the error with respect to the full NGS tip/tilt (up to 25\,Hz) from 43 to 29\,mas rms per axis; a weight on \truffle\ chosen on the other two data sets comes out close to one (1.0--1.1) and gives the same.

(ii)~\emph{Non-frozen turbulence, 0.5--10\,Hz.} In S1 the coherence is at least 0.99 in 2--10\,Hz; on sky it is 0.35--0.70 in 0.5--2\,Hz and 0.24--0.76 in 2--10\,Hz (the minimum at the 8\,Hz vibration, see below). The turbulence that changes while it drifts, or that sits in the pupil, is not carried across the rim, so Eq.~(\ref{eq:boundary}) cannot follow it. Its own tip/tilt is not the main loss: in a simulation of this night with synthetic screens it carried only 12--19\% of the NGS tip/tilt power in 2--10\,Hz.
The main loss arises in the decomposition, where the frozen-layer maps take up part of the non-frozen turbulence and Eq.~(\ref{eq:boundary}) turns it into spurious tip/tilt. Better separation of frozen and non-frozen components is therefore the main lever for improvement. The dip near 2\,Hz~(0.35) appears along the wind only, where the NGS carries excess power that \truffle\ does not reproduce, in all three data sets.

(iii)~\emph{The reference at high frequencies.} Without the DSM correction of the reference, the coherence in 2--10\,Hz would drop from 0.53 to 0.37 (G- versus Z-tilt, see above) and the transfer gain from 1.15 to 0.89. The remaining dips have other causes. At 8\,Hz the NGS carries a telescope vibration, and further ones at 18 and 49\,Hz; the LGS do not see them, because the launch telescopes are attached to the telescope, so the uplink and downlink displacements cancel. In 10--25\,Hz the NGS tip/tilt power exceeds the frozen-flow prediction for the fitted layers 5.5 times, and more beyond, where its detector noise reaches 10--100\% of the signal [Fig.~\ref{fig:sim}(c)]: the NGS is then no reference for the atmosphere, whereas S1 shows that \truffle\ itself remains accurate up to about 30\,Hz. Since the atmospheric tip/tilt spectrum falls steeply above $v/D\approx4$\,Hz, only 2\% of the NGS tip/tilt power (0.5\% of the frozen-flow prediction) lies above 10\,Hz; extending the comparison band to 100\,Hz changes the correlation by less than~0.01.

\runin{Conclusion}
A frozen-flow decomposition of tip/tilt-free LGS wavefront-sensor data contains the atmospheric tip/tilt: by the Leibniz--Reynolds transport theorem its rate of change equals the boundary integral of each layer's slopes along the pupil rim, the outer edge and the rim of the central obscuration. In simulation, \truffle\ recovers it with a coherence of 0.994 in 2--10\,Hz; on sky, from four AOF LGS and without any parameter fitted to the NGS, it reaches a correlation of 0.76 with the NGS tip/tilt%
, limited mainly by non-frozen turbulence near the ground; above about 10\,Hz, the NGS ceases to be a reference. The NGS is still needed below about 1\,Hz, but it can be dim and slow, and for telescope vibrations, which the LGS do not see (the latter can also be measured by the field-stabilization star far off axis).
The results shown here come from an 89\,s snapshot of archived data with non-causal processing. A causal version, in which the layer maps are updated every few tens of milliseconds by a few warm-started solver iterations, is under development; predicting by frozen-flow translation, it adds no phase lag beyond the computing latency (about 8\,ms on a GPU), at some loss of accuracy below~2\,Hz. The main lever for improvement is a better separation of the non-frozen turbulence; the decomposition and the on-sky analysis will be described in full in a forthcoming paper.

\begin{backmatter}
\bmsection{Funding} European Southern Observatory.

\bmsection{Acknowledgment} The authors acknowledge stimulating and useful discussions with S.~Oberti and A.~Berdeu. The simulations and paper editing were supported by \emph{Claude~Code Opus~5.5}.

\bmsection{Disclosures} The authors declare no conflicts of interest.

\bmsection{Data availability} Data underlying the results presented in this paper are not publicly available at this time but may be obtained from the authors upon reasonable request.
\end{backmatter}

\bibliography{refs}
\bibliographyfullrefs{refs}

\end{document}